\documentclass[conference]{IEEEtran}
\usepackage[T1]{fontenc}
\usepackage[utf8]{inputenc}
\usepackage{pgfplots}
\usepackage[binary-units=true]{siunitx}
\DeclareSIUnit{\bits}{bits}
\usepackage{amssymb}
\usepackage{subcaption} %
\usepackage{amsmath}
\usepackage{amsthm}
\usepackage{mathtools}
\usepackage{array}
\usepackage[noadjust]{cite}
\usepackage{pdfpages}
\usepackage{tikz}
\usepackage[acronym]{glossaries}
\usepackage{hhline}
\usepackage{multirow}
\usepackage{siunitx}
\DeclareUnicodeCharacter{2212}{−}
\usepgfplotslibrary{groupplots,dateplot}
\usetikzlibrary{patterns,shapes.arrows}
\pgfplotsset{compat=newest}
\usepackage[ruled,vlined]{algorithm2e}
\usepackage{todonotes}
\newcommand{\comment}[1]{}

\SetKwInput{KwInput}{Input}                %
\SetKwInput{KwInit}{Initialization}                %
\SetKwInput{KwFNU}{Factor Node Update} 
\SetKwInput{KwVNU}{Variable Node Update}
\SetKwInput{KwPost}{Posterior Distribution}
\SetKwInput{KwDamp}{Damping}
\DeclareSIUnit{\kmph}{kmph}
\newacronym{SCMA}{SCMA}{Sparse Code Multiple Access}
\newacronym{NOMA}{NOMA}{Non Orthogonal Multiple Access}
\newacronym{VEP}{VEP}{Vector Expectation Propagation}
\newacronym{VAMP}{VAMP}{Vector Approximate Message Passing}
\newacronym{OAMP}{OAMP}{Orthogonal Approximate Message Passing}
\newacronym{RE}{RE}{Resource Elements}
\newacronym{CB}{CB}{CodeBook}
\newacronym{FEC}{FEC}{Forward Error Coding}
\newacronym{BS}{BS}{Base Station}
\newacronym{AWGN}{AWGN}{Additive White Gaussian Noise}
\newacronym{VI}{VI}{Variational Inference}
\newacronym{KL}{KL}{Kullback-Lieber}
\newacronym{VN}{VN}{Variable Nodes}
\newacronym{FN}{FN}{Factor Nodes}
\newacronym{SVD}{SVD}{Singular Value Decomposition}
\newacronym{MMSE}{MMSE}{Minimum Mean Square Error}
\newacronym{SNR}{SNR}{signal-to-noise ratio}
\newacronym{CSI}{CSI}{Channel State Information}
\newacronym{BER}{BER}{Bit Error Rate}
\newacronym{BLER}{BLER}{Block Error Rate}
\newacronym{OFDM}{OFDM}{Orthogonal frequency-division multiplexing}
\newacronym{DC}{DC}{direct-current}
\newacronym{UMi}{UMi}{Urban microcell}
\newacronym{FG}{FG}{Factor Graph}
\newacronym{ISI}{ISI}{Inter-Symbol Interference}
\newacronym{ML}{ML}{Maximum Likelihood}
\newacronym{MUD}{MUD}{Multi-User Detection}

\newacronym{MF}{MF}{Matched Filter}

\newacronym{MU-MIMO}{MU-MIMO}{Multi-User Multiple-Input Multiple-Output}
\newacronym{LLRs}{LLRs}{Log-Likelihood Ratio}
\newacronym{LDPC}{LDPC}{Low Density Parity Check}
\newacronym{SISO}{SISO}{Soft-Input Soft-Output}
\newacronym{AMP}{AMP}{Approximate Message Passing}
\newacronym{LMMSE}{LMMSE}{Linear Minimum Mean Square Error}
\newacronym{IDD}{IDD}{Iterative Detection and Decoding}
\newacronym{MUI}{MUI}{Multi-User Interfernce}
\newacronym{MP}{MP}{Message Passing}
\newacronym{EP}{EP}{Expectation Propagation}
\newacronym{APP}{APP}{A Posteriori Probability}
\newacronym{DUIDD}{DUIDD}{Deep-Unfolded Interleaved Detection and Decoding}
\newacronym{GaBP}{GaBP}{Gaussian Belief Propagation}
\newacronym{BP}{BP}{Belief Propagation}
\newacronym{MI}{MI}{Mutual information}
\newacronym{BCE}{BCE}{Binary Cross Entropy}

\newacronym{LDS-QPSK}{LDS-QPSK}{Low-Density Signature Quadrature Phase Shift Keying}
\newacronym{LS}{LS}{least-square}

\newacronym{SER}{SER}{Symbol Error Rate}

\newacronym{GRU}{GRU}{Gated Recurrent Unit}
\newacronym{LiGRU}{LiGRU}{Light Gated Recurrent Unit}
\newacronym{BN}{BN}{Batch Normalization}
\newacronym{LSTM}{LSTM}{Long Short Term Memory}
\newacronym{RNN}{RNN}{Recurrent Neural Networks}

\newacronym{CCE}{CCE}{Categorical Cross Entropy}

\newacronym{GNN}{GNN}{Graph Neural Networks}
\newacronym{CNN}{CNN}{Convolutional Neural Networks}
\newacronym{DNN}{GNN}{Deep Neural Networks}
\newacronym{GATs}{GATs}{Graph Attention Networks}
\newacronym{ReLU}{ReLU}{Rectified Linear Units}
\newacronym{MLP}{MLP}{Multi Layer Perceptrons}
\newacronym{FGNN}{FGNN}{Factor Graph Neural Network}

\newlength{\dhatheight}

\usepackage{eso-pic}
\newcommand{\ieeenotice}{\AddToShipoutPictureBG*{\AtPageLowerLeft{\put(\LenToUnit{0.08\paperwidth},\LenToUnit{0.45cm}){\parbox[b]{0.84\paperwidth}{\scriptsize\centering \copyright~2025 IEEE. Personal use of this material is permitted. Permission from IEEE must be obtained for all other uses, in any current or future media, including reprinting/republishing this material for advertising or promotional purposes, creating new collective works, for resale or redistribution to servers or lists, or reuse of any copyrighted component of this work in other works.\\ Accepted version. Published in Proc.\ IEEE ICMLCN 2025, DOI: 10.1109/ICMLCN64995.2025.11140474.}}}}}
\IEEEoverridecommandlockouts
\begin{document}
\title{Message Passing GNN for Graph Based Wireless Communication Models}

\author{
\IEEEauthorblockN{Arthur Michon, Charly Poulliat\\\
\IEEEauthorblockA{University of Toulouse, Toulouse INP, Toulouse, France}
firstname.name@toulouse-inp.fr
}
\and
    
    \IEEEauthorblockN{Antonio Maria Cipriano}
    \IEEEauthorblockA{\textit{THALES SIX GTS},    Gennevilliers, France \\
    antonio.cipriano@thalesgroup.com}
\thanks{This work has been funded by the French National Research Agency project EVASION, grant reference ANR-20-CE25-0008-01, and AI4CODE project, grant reference ANR-21-CE25-0006.}}

\maketitle
\ieeenotice

\begin{abstract}

This paper presents a message passing \gls{GNN} for symbol estimation in different communication scenarios presented under a unique system model. Even if the properties such as the correlations or sparsity of the channel matrix may vary, the use of the underlying graph representation enables a generic definition of learned or non-learned message-passing algorithm for different communication types. We highlight how the prepossessing of the channel matrix brings changes in the graph and how this impacts the definition of \gls{GNN}. To this end, we compare \gls{FGNN} which are directly based on the adjacency of the channel matrix to \gls{GNN} defined on a transformed graph. The resulting neural networks may be used alone to estimate the symbol distribution or may be helped by  a \gls{SISO} detector which provide prior information to the GNN. 
Our results show that depending on the scenario \gls{FGNN} may not always converge and estimate the transmitted symbols. Yet we show that they can outperform non-learned receivers such as \gls{LMMSE} or \gls{VEP}.

\end{abstract}

\glsresetall

\section{Introduction} 
\label{sec:introduction}

Wireless communication systems, such as those operating over \gls{ISI} channels and \gls{MU-MIMO} systems, can be effectively modeled using factor graphs, which provide a structured representation of the dependencies between the different communication elements. Factor graphs enable an efficient graphical representation and help to support the derivation of detection or estimation algorithms, such as message-passing-based iterative algorithms. From this graph-based perspective, complex wireless communication scenarios can be well analyzed and optimized. In addition, it is possible to exploit this representation to define neural networks adapted to it.

There is a growing interest in investigating the use and the best-suited structure of \gls{GNN}-based detectors to improve performance over \gls{SISO} detection algorithms such as \gls{LMMSE} or message passing algorithms rooted in Bayesian inference such as \gls{VAMP} \cite{VAMPrangan}, \gls{OAMP} \cite{OAMPping}. In the following, we illustrate our purpose considering the vector implementation of \gls{EP} \cite{minka2013expectation} proposed in \cite{EP} for \gls{MU-MIMO}, which will be noted  \gls{VEP}. This message-passing algorithm is an iterative algorithm, in which internal iterations are often referred to as \emph{auto}-iterations.

Message passing \gls{GNN} introduced in \cite{gilmer2017neuralmessagepassingquantum,yoon2019inferenceprobabilisticgraphicalmodels} have been adapted to \gls{MUD} in \cite{scotti2020graph}. The primary purpose was to enhance the posterior distribution with \gls{LMMSE} detection. This neural network was then used for message-passing receivers to improve their performance. In this context, GEPnet \cite{kosasih2022graph}%
uses \gls{GNN} to improve \gls{VEP} with the use of the estimated mean and variances during one auto iteration. In \cite{he2023messageGAMPnet}, \gls{GNN} has been used to improve \gls{AMP} receivers. \cite{he2023gnnenhanced} gives a more extensive description of the characteristics and properties of the joint use of the \gls{GNN} with iterative detectors.

While the preceding approaches are quite general in the proposed \gls{GNN} structures, with few specific optimizations with regards to the underlying structure, some works tried to define a \gls{GNN} tailored to the underlying factor graph structure and try to link the obtained solution to the sum-product algorithm which is the most widely approach used on this kind of graphs. The authors of \cite{zhang2023factorgraphneuralnetworks} have defined a \gls{FGNN}, showing how it can mimic \gls{BP}, and exploit some properties of the graph and the algorithm to reduce its complexity.
A main application of this framework is the iterative decoding \gls{LDPC} codes, which are inherently based on factor graphs. In \cite{satorras2021neuralenhancedbeliefpropagation} the authors have proposed a message-passing graph neural network-based enhancements to \gls{BP} \gls{LDPC} decoders.
Then, \cite{cammerer2022graph} provided a systematic approach, offering a framework for future \gls{FGNN} research in physical-layer communications. Recent advances in this direction can be found in the work on joint equalization and decoding \cite{clausius2024graph}, which adopts an approach inspired by \cite{cammerer2022graph}.

In this paper, we aim to further investigate message-passing GNN for graph-based wireless
Communication models. Our contributions can be summarized as follows.
First, we present a unified view of a transceiver compatible with a factor graph representation in section \ref{sec:modele}. In section \ref{sec:GNN}, we present \gls{GNN} module for symbol estimation for bipartite graph representation with a single type of node, and factor graph representation which have two types of node. 
The different \gls{GNN} equations are defined to be compatible with different message-passing detectors and several types of \gls{CSI}. In section \ref{sec:evaluations}, we show how sensitive to the underlying graph's structure the different considered neural networks are.

\section{System Model} 
\label{sec:modele}

Some communication models such as \gls{ISI} or \gls{MU-MIMO} channels can be represented on factor graphs which are a subcategory of bipartite graphs, ie. the set of nodes can be divided into two sub-classes. For factor graphs they are usually referred to as \gls{FN} and \gls{VN}. This graph is defined as  $G(E,V,F)$, where $E$ is the set of edges, $V$ is the set of \gls{VN} and $F$ is the set of \gls{FN}. Let $\mathbf{{A}}$ be the associated adjacency matrix of the bipartite graph. For a graph with $K$ \gls{VN}s and $L$ \gls{FN}s, $A$ has size $L\times K$.
Different communications and detectors bring different adjacency matrices.

Let us define a wireless communication model based on a factor graph. Every variable node transmits message bits $\mathbf{c}_k$ which are then independently mapped to a zero mean constellation $\Omega$ using the function $\pi : \mathbb{F}_2^J\rightarrow \Omega \subset \mathbb{C}$, where $|\Omega|=M, \; J=log_2(M)$, and $\mathbb{F}_2$ is the binary finite field. For simplicity, we also assume the same constellation for all variable nodes, but it can be different in practice. The complex symbol are $\Tilde{x}_k\in \Omega$. The signal received at the \gls{BS} can be written as
\begin{equation}
    \Tilde{\mathbf{y}} = \Tilde{\mathbf{H}}\Tilde{\mathbf{x}}+\tilde{\mathbf{n}}
\end{equation}
where $\Tilde{\mathbf{y}} =[\Tilde{y}_1,..,\Tilde{y}_{\tilde{L}}]^T\in \mathbb{C}^{\tilde{L}\times 1} $ and  $\Tilde{\mathbf{x}} =[\Tilde{x}_1,..,\Tilde{x}_{\tilde{K}}]^T\in \mathbb{C}^{\tilde{K}\times 1} $ are respectively the received and the emitted signals, $\Tilde{\mathbf{H}} =[[\Tilde{h}_{l,k}]_{k=1..\tilde{K}}]_{l=1..\tilde{L}}\in \mathbb{C}^{\tilde{L}\times \tilde{K}}$, where $\Tilde{h}_{l,k}$ represents the effective channel between node $k$ and node $l$. 
$\mathbf{n} \sim \mathcal{CN} (0,\Tilde{\sigma}^2 I_{\tilde{L}}) $ represents the zero mean complex circular \gls{AWGN} with covariance matrix $\Tilde{\Sigma}=\Tilde{\sigma}^2\mathbf{I}_{\tilde{L}}$, where $\mathbf{I}_{\tilde{L}}$ is the identity matrix of size $\tilde{L}$. 

On this representation, a \gls{MU-MIMO} where every user transmits to every antenna at the \gls{BS} is obtained by setting $K$ the number of users, $L$ the number of receiving antennas and $\tilde{\mathbf{H}}$ is the spatial correlation matrix. An \gls{ISI} model with $N_s$ symbols means that $K=N_s$ and $L=N_s+L_c-1$ where $L_c$ is the channel memory. 

The real equivalent of the model is considered throughout this paper. This model is given as $\mathbf{x} = [\mathbf{Re}(\Tilde{\mathbf{x}})^T \; \mathbf{Im}(\Tilde{\mathbf{x}})^T]^T\in \mathbb{R}^{2\tilde{K}\times 1}$, $\mathbf{y} = [\mathbf{Re}(\Tilde{\mathbf{y}})^T \; \mathbf{Im}(\Tilde{\mathbf{y}})^T]^T\in \mathbb{R}^{2\tilde{L}\times 1}$ and
$\mathbf{H} = \begin{bmatrix}  \mathbf{Re}(\Tilde{\mathbf{H}}) & -\mathbf{Im}(\Tilde{\mathbf{H}}) \\  \mathbf{Im}(\Tilde{\mathbf{H}}) & \mathbf{Re}(\Tilde{\mathbf{H}})\end{bmatrix} \in \mathbb{R}^{2\tilde{L}\times 2\tilde{K}}$. Note that the noise variance is now $\sigma^2 = \Tilde{\sigma}^2/2$. Throughout this paper, the number of users and receiving antennas is written as $K=2\tilde{K}$ and $L=2\tilde{L}$ respectively.

The detector aims to estimate the transmitted symbol given the \gls{CSI}. The optimal MAP solution is obtained when maximizing the a posteriori probability $p(\mathbf{x}|\mathbf{y},\mathbf{H},\mathbf{\sigma}^2)$, but its complexity is usually prohibitive.

Message-passing algorithms for detection have been extensively studied and may be divided into two subcategories. In the first category, the algorithms jointly process every antenna at the receiver such as \gls{VEP} or \gls{OAMP}. For the second category, the algorithms process each antenna independently such as \gls{AMP} or \gls{BP}. These algorithms aim to compute a distribution $q(.)$ to approximate $p(.)$. Classically, this minimization problem is done considering that $q(.)$ is taken from an exponential distribution family.

We now briefly describe the \gls{VEP} algorithm, considered in the following of this paper to illustrate our purposes. \gls{VEP} processes jointly multiple \gls{FN}. In our setting, it processes every factor node at once. This leads to a \gls{FG} with a single \gls{FN} denoted as $\tilde{l}$ and to the \textit{Vector} mention in the name of the algorithm. 
Indices $k\rightarrow \tilde{l}$ refer to as the mean and variance of the message from the \gls{VN} $k$ to the \gls{FN} $\tilde{l}$, $\tilde{l}\rightarrow k$ refer to as the mean and variance of the message for the \gls{FN} $\tilde{l}$ to the \gls{VN} $k$ and $\hat{\mu},\hat{\sigma}$ are the mean and variance of the current estimated distribution. $\beta$ is a damping factor.
Algorithm \ref{alg:VEP} outlines the overall \gls{VEP} procedure, where $\beta$ represents the damping coefficient of the detector. As this algorithm is extensively covered in the literature, we omit a detailed derivation here. It is worth noting that, in the absence of auto-iterations, the \gls{VEP} procedure simplifies to the \gls{LMMSE} method.

\begin{algorithm}[!ht]
\DontPrintSemicolon
  \KwInput{$\mathbf{H}$, $\mathbf{y}$, $\sigma$ }
  \KwInit{Set $\mu_{\tilde{l}\rightarrow k}^{(-1)} = 0$ and  $\sigma_{\tilde{l}\rightarrow k}^{(-1)} = +\infty$} 
  
  $q^{(-1)}(x_k|y) = p_0(x_k)$ \\
 
  \For{t=0..T}
    {
        $\hat{\mu}_k^t = \sum_{\alpha \in \Omega_k} q^{t-1}\left(x_k=\alpha \mid \mathbf{y}\right) \alpha_l$ \\
        $\hat{\sigma}_k^t = \sum_{\alpha \in \Omega_k} q^{t-1}\left(x_k=\alpha \mid \mathbf{y}\right) |\alpha_l-\hat{\mu}_{k}^t|^2$
        
        \KwVNU{\\
        $\sigma_{k\rightarrow \tilde{l}}^{t}=\frac{\hat{\sigma}_k^{t}\sigma_{\tilde{l}\rightarrow k}^{t-1}}{\sigma_{\tilde{l}\rightarrow k}^{t-1}-\hat{\sigma}_k^{t}}$\\
        $\mu_{k\rightarrow \tilde{l}}^{t}=\sigma_{k\rightarrow \tilde{l}}^{t}\left(\frac{\hat{\mu}_k^{t}}{\hat{\sigma}_k^{t}}-\frac{\mu_{\tilde{l}\rightarrow k}^{t-1}}{\sigma_{\tilde{l}\rightarrow k}^{t-1}}\right)$}
        \KwDamp{\\
        $\mu_{k\rightarrow \tilde{l}}^t = \beta\mu_{k\rightarrow \tilde{l}}^t + (1-\beta)  \mu_{k\rightarrow \tilde{l}}^{t-1}$  $\sigma_{k\rightarrow \tilde{l}}^t = \beta\sigma_{k\rightarrow \tilde{l}}^t + (1-\beta) \sigma_{k\rightarrow \tilde{l}}^{t-1}$ 
        }
        \KwFNU{\\
        Set $\mathbf{\Sigma}^{pri} = diag(\sigma_{k\rightarrow \tilde{l}}^t)$ and $\mathbf{C_y} = \mathbf{H} \mathbf{\Sigma}_k^{pri} (\mathbf{H})^H + \sigma^2 \mathbf{I}$

        $\sigma_{\tilde{l}\rightarrow k}^{t} = (\mathbf{H}_k^H \mathbf{C_y}^{-1} \mathbf{H}_k)^{-1}- \sigma_{k\rightarrow \tilde{l}}^{t}$ \\
        $\mu_{\tilde{l}\rightarrow k}^{t} = \mu_{k \rightarrow \tilde{l}}^{t}+ \frac{\mathbf{H}_k^H \mathbf{C_y}^{-1} }{\mathbf{H}_k^H \mathbf{C_y}^{-1} \mathbf{H}_k}(\mathbf{y}-\mathbf{H}_k\mu_{k\rightarrow \tilde{l}}^t)$
        }
        \KwPost{\\
        $ q^t(x_k|\mathbf{y}) = p_0(x_k)  \mathcal{CN}(x_{k},\mu_{\tilde{l}\rightarrow k}^t, \sigma_{\tilde{l}\rightarrow k}^t)$
        
        }
    }  
\caption{Vector Expectation Propagation}
\label{alg:VEP}
\end{algorithm}

\section{Graph neural networks}
\label{sec:GNN}

The motivation behind using a GNN to estimate the symbol distribution is that the joint posterior probability distribution of the transmitted symbols is approximated in \gls{AMP} and \gls{VEP} by the product of $K$ independent Gaussian distributions.  The issue with this approximation is that, if the variables are still correlated after the factor node update, then the hypothesis of independent Gaussian distributions does not hold. As a consequence, this approximation leads to performance degradation. 

We now briefly review a generic structure for a message-passing \gls{GNN} \cite{gilmer2017neuralmessagepassingquantum}. Let us consider a simple homogeneous graph $G(E,V) $ with $K$ nodes (or vertices) $V$. We note $\mathbf{U}=[\mathbf{u}_k]_{k=1..K}\in \mathcal{R}^{K\times N_u}$, where $\mathbf{u}_k$ are features vectors of dimension $N_u$ associated to node $k$.
The authors of \cite{velivckovic2023everything} present a unified view of \gls{GNN} and how to introduce different types of layers. 
The general equations of a message-passing \gls{GNN} can be written for an iteration $(n)$ as
\begin{align}
    \mathbf{m}_{j\rightarrow k}^{(n)} &= \psi([\mathbf{u}_k^{(n-1)},\mathbf{u}_j^{(n-1)}]) \\
    \mathbf{u}_k^{(n)} &= \phi(\mathbf{u}_k^{(n-1)},\bigoplus_{j\in \mathcal{N}(k)} \mathbf{m}_{j\rightarrow k}^{(n)})
    \label{eq:aggregMP}
\end{align}

In the preceding equations, the functions $\phi(.)$ and $\psi(.)$ are learnable functions of a given network such as dense, convolution, or recurrent neural networks and $\bigoplus$ is an aggregation operator or function such as sum, mean, or min. $[.,.]$ (brackets with a comma) within the arguments of the learnable functions represents the concatenation of two quantities. $\mathbf{m}_{j\rightarrow k}^{(n)}$ are vector messages from the node $j$ to the node $k$. It is also possible to learn the aggregation function, using some attention mechanisms, see for example \cite{brody2022attentive,veličković2018graph}. In this paper, the aggregation function is the sum operator. The authors of \cite{battaglia2018relational} mention that adding some hyperparameters to the network helps it to converge to a better solution. Hyperparameters usually come from the domain knowledge on which the algorithm is applied. For wireless communications, this could be the knowledge of the channel and the noise variance. If the knowledge refers to a property concerning the interaction between the nodes $k,j\in[K]$, it can be defined as an edge attribute $\mathbf{e}_{j\rightarrow k}$ or an attribute on node $k$ $\mathbf{e}_k$, independent of the iteration index and added to equation \eqref{eq:aggregMP}. This can be written as

\begin{align}
    \mathbf{m}_{j\rightarrow k}^{(n)} &= \psi([\mathbf{u}_k^{(n-1)},\mathbf{u}_j^{(n-1)}, \mathbf{e}_{j\rightarrow k}]) \\
    \mathbf{u}_k^{(n)} &= \phi(\mathbf{u}_k^{(n-1)},[\bigoplus_{j\in \mathcal{N}(k)} \mathbf{m}_{j\rightarrow k}^{(n)}, \mathbf{e}_k])
\label{eq:aggregMP2}
\end{align}

A common choice for $\phi(.)$ is to consider the use of a \gls{GRU}. Here we follow the choice in \cite{scotti2020graph,he2023gnnenhanced,kosasih2022graph} who add a dense layer $D_u$ after the GRU. The hidden state of the GRU is referred to as $\mathbf{g}_k^{(n)}$, and the node's features vector $\mathbf{u}_k^{(n)}$ at iteration $(n)$ is the output of $D_u$. Taking into account the introduction of the hidden state of the \gls{GRU} and because it is followed by a dense layer, equation \eqref{eq:aggregMP2} can be rewritten as
\begin{equation}
    [\mathbf{u}_k^{(n)}, \mathbf{g}_k^{(n)}] = \phi(\mathbf{g}_k^{(n-1)} ,[ \bigoplus_{j\in \mathcal{N}(k)} \mathbf{m}_{j\rightarrow k}^{(n)}, \mathbf{e}_k ])
\end{equation} 
and $\phi(.)$ can be explicitly unrolled as

\begin{align}
    \mathbf{g}_k^{(n)} &= GRU(\mathbf{g}_k^{(n-1)} ,[ \bigoplus_{j\in \mathcal{N}(k)} \mathbf{m}_{j\rightarrow k}^{(n)}, \mathbf{e}_k ]) \\
    \mathbf{u}_k^{(n)} &= D_u(\mathbf{g}_k^{(n)})
\end{align}

For function $\psi(.)$, we arbitrarily choose to use a \gls{MLP}.

In the next sections, we will present two approaches for using this message-passing neural network to estimate bits or symbols for our system model. It can be defined directly on the factor graph stemming from $\mathbf{H}$ which leads to a module called \gls{FGNN}, see section \ref{subsec:FGNN}. The other approach is to work on a bipartite graph based on $\mathbf{H}^T\mathbf{H}$. This will be discussed in section \ref{subsec:bipartiteGNN}.

\subsection{GEPnet}
\label{subsec:bipartiteGNN}

In this subsection we present the different works related to the framework proposed initially by \cite{scotti2020graph}. This work proposed a message-passing \gls{GNN} to estimate the posterior distribution in a multi-user communication scenario. Instead of working directly on the factor graph associated with $\mathbf{H}$, the authors proposed to work on a graph based on $\mathbf{H}^T\mathbf{H} \in \mathcal{R}^{N_t\times N_t}$.
Similar transformation of the graph was studied in \cite{colavolpe2011siso}. The neural network works only on the interactions between the different \gls{VN}s. \footnote{We use this module within an iterative detector we use exponent $(t,n)$ to describe the variable value during auto-iteration $t$ and network iteration $n$.}

First, let us introduce the MIMO-GNN module as presented in \cite{scotti2020graph}. The information about the channel and noise variance are edge attributes added within $\psi(.)$ through the node attribute $\mathbf{e}_{j\rightarrow k} = [\mathbf{h}_k^T\mathbf{h}_j,\sigma^2]$. 
$\mathbf{u}_k^{(t,n)}\in \mathbb{R}^{1\times N_u}$ are the feature vectors carrying the information about the node $k$ during auto-iteration $t$ and network iteration $n$, initialized by the attribute $\mathbf{e}_k^{(0,0)} = D_{in}([\mathbf{y}^T\mathbf{H}_k,\mathbf{h}_k^T\mathbf{h}_k,\sigma^2])$.
$D_{in}$ is a dense layer of size $N_u$. 

 Since the graph is based on $\mathbf{H}^T\mathbf{H}$, $\mathcal{N}(k)$ consists of every variable node $j\neq k$ that is connected to a factor node which is also connected to node $k$. For example, considering a \gls{MU-MIMO} model, it consists of every transmitting antenna except the antenna $k$. The layers $\psi(.),\phi(.)$ in this framework are the same as the ones presented above.

After $N$ iterations, the posterior distribution is estimated with  $q_{0}\left(x_{k}=\alpha \mid \mathbf{y}\right) = Softmax(D_{out}(\mathbf{u}_k^{(N)}))$. $D_{out}$ consists of 3 successive dense layers with \gls{ReLU} activation and size $N_{R_1}=d_{out}$, $N_{R_2}=N_{R_1}/2$, $N_{R_3} = M$.

This module can then be jointly used with a \gls{SISO} detector to improve performance. It uses the different means and variances estimated during auto-iterations to compute the posterior distribution. The information from the \gls{SISO} detector is given to the neural network with attribute $\mathbf{e}_k^t$. Its definition depends on the detector and in the case of iterative detectors, it is updated at every auto-iteration $t$. Since the \gls{GNN} aims to estimate the posterior distribution, this attribute is defined as the mean and variance after the factor node update. For \gls{VEP}, it is defined as: $\mathbf{e}_k^t = [\mu_{\tilde{l}\rightarrow k}^t,\sigma_{\tilde{l}\rightarrow k}^t]$.

In comparison with the state-of-the-art papers, we observed that the concatenation of another attribute on node $k$ at the beginning of each \gls{GNN} iteration helped to converge to a better solution. This embedding is defined as 
\begin{equation}
    \mathbf{u}_k^{(t,n-1)} \leftarrow [\mathbf{u}_k^{t,n-1}, \hat{\mathbf{e}}_k^t]
\end{equation}
where $\hat{\mathbf{e}}_k^t = [\hat{\mu}_{k}^t,\hat{\sigma}_{k}^t]$ are the mean and variance of the posterior probability estimated from the previous auto-iteration. Algorithm \ref{alg:GNNmoduleBis} summarizes the proposed neural network, while figure \ref{fig:GNN} shows the graph with the embeddings in red. There is no link between nodes with the same index since we aggregate only over the other \gls{VN}s.

\begin{algorithm}[!ht]
\DontPrintSemicolon
   
  \KwInit{$\mathbf{g}_k^{(0,0)} = 0$, $\mathbf{u}_k^{(0,0)} = \mathbf{e}_k^{(0,0)}$,
  $\mathbf{e}_{j\rightarrow k} = [\mathbf{H}_k^T\mathbf{H}_j,\sigma^2]$}

    \KwInput{$\mathbf{u}_k^{(t,0)}= \mathbf{u}_k^{(t-1,N)}$, $\mathbf{g}_k^{(t,0)} = \mathbf{g}_k^{(t-1,N)}$, $\mathbf{e}_k^t$,$\hat{\mathbf{e}}_k^t = [\hat{\mu}_{k}^t,\hat{\xi}_{k}^t]$}
  
  \For{n=1..N}
    {
    
    $\mathbf{u}_k^{(t,n-1)} \leftarrow [\mathbf{u}_k^{(t,n-1)}, \hat{\mathbf{e}}_k^t]$\\    
    $\mathbf{m}_{j\rightarrow k}^{(n)} = \psi([\mathbf{u}_k^{(t,n-1)},\mathbf{u}_j^{(t,n-1)},\mathbf{e}_{j\rightarrow k}])$   \\  
    $[\mathbf{u}_k^{(t,n)}, \mathbf{g}_k^{(t,n)}] = \phi(\mathbf{g}_k^{(n-1)} ,[ \bigoplus_{j\in \mathcal{N}(k)} \mathbf{m}_{j\rightarrow k}^{(n)}, \mathbf{e}_k^t ])$
    }
    \KwPost{\\
    $q_{0}\left(x_k \mid \mathbf{y}\right) = Softmax(D_{out}(\mathbf{u}_k^{(t,N)}))$ \\
    }
\caption{GNN Module enhanced}
\label{alg:GNNmoduleBis}
\end{algorithm}

\subsection{Factor Graph Neural Network}
\label{subsec:FGNN}

In this subsection, we present graph neural networks directly defined on the factor graph associated with $\mathbf{H}$. A \gls{GNN} for a factor graph may be separated as two sub-networks formulated as in the introduction of this section. One network is used to update the variable nodes' feature vectors, and the other one updates the factor nodes' feature vectors. We set $k$ and $\mathbf{U=[\mathbf{u}_k]_{k=1..K}}\in \mathcal{R}^{K\times N_v}$ be respectively the index and feature vectors of size $N_v$ for \gls{VN}s. $l$ and $\mathbf{F}=[\mathbf{f}_{l}]_{l=1..L}\in \mathcal{R}^{L\times N_f}$ the indices and embeddings of size $N_f$ for \gls{FN}s, for simplicity $N_v=N_f$. $\mathbf{m}_{k\rightarrow l} $ and $\mathbf{m}_{l\rightarrow k}$ are the message from \gls{VN} $k$ to \gls{FN} $l$ and  the message from \gls{FN} $l$ to \gls{VN} $k$. 

Similarly to the neural networks we introduced previously, the initialization and update equations can be refined with some prior knowledge such as \gls{CSI} or mean and variances estimated by a \gls{SISO} detector. 
This was used for channel decoding in \cite{cammerer2022graph} where the only prior information is on the variable nodes in the form of \gls{LLRs} $\mathbf{\lambda}$, and there is no information on the factor nodes. In this case the initialization is done as $\mathbf{u}_{k}^{(0,0)} = \phi_{V}^{(0)}(\mathbf{\lambda})$ and $\mathbf{f}_{l}^{(0,0)} = \mathbf{0}$ where $\phi_{V}^{(0,0)}$ is a simple fully connected layer to project the likelihoods to the feature domain. Then given this initialization, the first nodes to be updated are the factor nodes. 
Inversely, for channel equalization and without any pre-processing, only the received signal $\mathbf{y}$ is available to the neural network. It is used as a prior information on the factor nodes. The authors of \cite{clausius2024graph} propose the following initialization: $\mathbf{f}_{l}^{(0,0)} = \phi_{F}^{(0)}(\mathbf{y}_l)$ and $\mathbf{u}_k^{(0,0)} = \mathbf{0}$. In this case, the first update is done on the variable nodes. 
Algorithm \ref{alg:fgGNN} shows the iterative procedure of a \gls{GNN} for a factor graph. $\phi_{V}, \phi_{F}, \psi_{V}, \psi_{F}$ are all learnable layers defined as $\phi$ and $\psi$ in the introduction of this section. 
$\mathbf{e}_k^{(0,0)},\tilde{\mathbf{e}}_l^{(0,0)}$ are initialization features for \gls{VN} and \gls{FN},
$\hat{\mathbf{e}}_k^t, \mathbf{e}_k^t$ are \gls{VN} attributes,
$\tilde{\mathbf{e}}_l^t$ are \gls{FN} attributes
$\mathbf{e}_{l\rightarrow k}^t,\mathbf{e}_{k\rightarrow l}^t$ are directed edge attributes.  The definitions of these different quantities depends on the detection algorithm and \gls{CSI}. They can be learnable or not.

 \begin{algorithm}[!ht]
\DontPrintSemicolon
  \KwInit{Set $\mathbf{f}_{l}^{(0,0)} = \tilde{\mathbf{e}}_l^{(0,0)}$, $\mathbf{u}_k^{(0,0)} =\mathbf{e}_k^{(0,0)}$} 
  \KwInput{$\mathbf{u}_k^{(t,0)}= \mathbf{u}_k^{(t-1,N)}$, $\mathbf{g}_k^{(t,0)} = \mathbf{g}_k^{(t-1,N)}$, $\mathbf{f}_l^{(t,0)}= \mathbf{f}_k^{(t-1,N)}$, $\mathbf{\tilde{g}}_l^{(t,0)} = \mathbf{\tilde{g}}_l^{(t-1,N)}$, $\mathbf{E}^t$}
  
  \For{n=1..N}
    {
    \KwVNU{\\
        $\mathbf{m}_{l \to k}^{(n)} = \psi_{V} \left( \left[ \mathbf{f}_{l}^{(t,n-1)} , \mathbf{u}_{k}^{(t,n-1)} , \mathbf{e}_{l \to k}^t \right] \right)$ \\
        [$\mathbf{u}_{k}^{(t,n)}, \mathbf{g}_k^{(t,n)}] = \phi_{V} \left(\mathbf{g}_k^{(t,n-1)}, \left[ \bigoplus_{l \in \mathcal{U}(k)} \mathbf{m}_{l \to k}^{(n)} , \mathbf{e}_{k}^t \right] \right)$
    }    
    \KwFNU{\\    
            $\mathbf{m}_{k \to l}^{(n)} = \psi_{F} \left( \left[ \mathbf{u}_{k}^{(t,n)} , \mathbf{f}_{l}^{(t,n-1)}  , \mathbf{e}_{k \to l}^t   \right] \right)$ \\
            [$\mathbf{f}_{l}^{(t,n)}, \tilde{\mathbf{g}}_l^{(t,n)}] = \phi_{F} \left(\tilde{\mathbf{g}}_l^{(t,n-1)} , \left[ \bigoplus_{k \in \mathcal{V}(l)} \mathbf{m}_{k \to l}^{(n)} , \Tilde{\mathbf{e}}_{l}^t \right] \right)$    
    }
    }
\caption{Factor graph GNN}
\label{alg:fgGNN}
\end{algorithm}
In algorithm \ref{alg:fgGNN}, $\mathbf{E}^t$ is the set of all available node and edge attributes.

Without any \gls{CSI} we call the module \gls{FGNN} and $\tilde{\mathbf{e}}_l^{(0,0)}=\psi_{F}^{0}(y_l)$, every other attributes are set to $0$. 
With only \gls{CSI} we call the module FGNN-CSI and $\tilde{\mathbf{e}}_l^{(0,0)}=\psi_{F}^{0}(\left( \left[ y_{l}, \mathbf{H}_{l} \mathbf{H}_{l}^{T}, \sigma^2 \right] \right))$, $\mathbf{e}_{l\rightarrow k} = [H_{k,l}, \sigma^2]$ the others are set to $0$. 

\begin{figure*}[t!]
\centering
\begin{subfigure}{{0.45\textwidth}}
  \centering
  \includegraphics[width=0.87\linewidth]{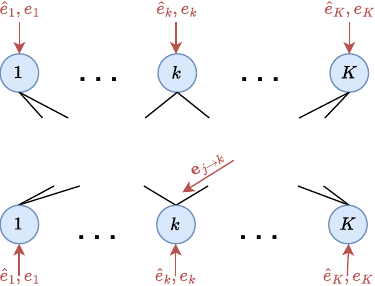}
  \caption{GNN module Bipartite Graph}
  \label{fig:GNN}
\end{subfigure}%
\hfill
\begin{subfigure}{{0.45\textwidth}}
  \centering
  \includegraphics[width=0.87\linewidth]{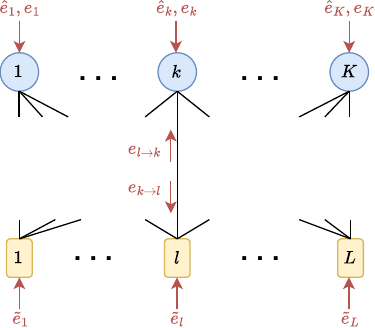}
  \caption{FGNN module Factor Graph}
  \label{fig:FGNN}
\end{subfigure}
\caption{Detailed view of embeddings available on the graph}
\label{fig:FGNN_overview}
\end{figure*}

With \gls{VEP} we call the module FGNN-VEP and initialize $\tilde{\mathbf{e}}_l^{(0)}=\psi_{F}^{0}\left( \left[ y_{l}, \mathbf{H}_{l} \mathbf{H}_{l}^{T}, \sigma^2 \right] \right)$. 
The mean and variance of \gls{VEP} are available for the message between the different nodes so $\mathbf{e}_{l\rightarrow k}^t=\left[\mu_{\tilde{l}\rightarrow k}^t,\sigma_{\tilde{l}\rightarrow k}^t,H_{k,l}^t, \sigma^2\right],\mathbf{e}_{k\rightarrow l}^t=\left[\mu_{k\rightarrow \tilde{l}}^t,\sigma_{k\rightarrow \tilde{l}}^t\right]$ and the other attributes are set to zero. Note that in this paper, \gls{VEP} processes jointly every \gls{FN} but we decided to keep the FGNN on the graph with $L$ \gls{FN}s, experiments gave better results with this method. Figure \ref{fig:FGNN} represent the graph and the embedding on each nodes and links.

\section{Simulation Results} 
\label{sec:evaluations}

In this section, we present results for the different detection methods that have been presented above. Simulations were done using Tensorflow. The constellations are all gray-mapped QPSK. Every transmission is done with perfect \gls{CSI}, \gls{SNR} is defined as 
\begin{equation}
    SNR=\frac{E||\mathbf{x}||_2^2}{E||n||_2^2}
\end{equation}

Two communication scenarios are presented. First, we simulate a channel with \gls{ISI} for one user. Then we simulate an uplink \gls{MU-MIMO} scenario. We compare non-learned \gls{MMSE} and \gls{VEP} to the learned modules. We call "GEPnet-MMSE" the use of the GNN module from algorithm \ref{alg:GNNmoduleBis} with \gls{MMSE} prior detection. 
Full lines with star markers are for \gls{MMSE} and its associated learned \gls{GNN}, and dotted lines with cross markers correspond to \gls{VEP}. In blue are the non-learned algorithms, in brown are the ones combined with FGNN, and in pink are the ones combined with GEPnet.
The curves in green are for the \gls{FGNN} module and in red are the FGNN-CSI.

Regarding complexity, in practice, we use the same dimension parameters for every $\phi, \phi_V, \phi_F$ and for $\psi, \psi_V, \psi_F$. Since \gls{FGNN}s use two node updates,  they are almost twice as complex as \gls{GNN}. 
For example, considering a fully connected graph with $K=L$, \gls{FGNN}s are twice as complex as \gls{GNN}s. But if  $K\neq L$ then the number of multiplications slightly changes between the variable node update and the factor node update.

The training of the network uses the stochastic gradient descent method in conjunction with the Adam optimizer. %
We use the \gls{BCE} loss between \gls{LLRs} obtained from the estimated symbol and the transmitted bits. The network is trained during 500 epochs. In each epoch, we iterate 100 times over 2 batches of 512 bits to simulate the transmission. We observed that the use of small batches brings better performance. A learning rate of 0.001 is applied. To test the final \gls{BER}, the model with the best loss is loaded. The \gls{MLP}s $\psi$ have 3 layers, $N_{\psi_1}=d$, $N_{\psi_2}=N_{\psi_1}/2$ and $N_{\psi_3} = N_u$ with $d=64$, $N_u=8$ and \gls{ReLU} activation functions. $d_out$ also has size $64$. The damping factor of each auto-iteration is also learned.

The amount of iterations in \gls{VEP} is $T=3$. Without any iterative detector the amount of iteration inside the \gls{GNN} is equal to $N=10$, and with \gls{VEP} it is set to $N=3$ to have an equivalent amount of iterations in total.

\subsubsection{Uplink \gls{MU-MIMO}} 
\begin{figure}[h]
    \includegraphics[width=.48\textwidth]{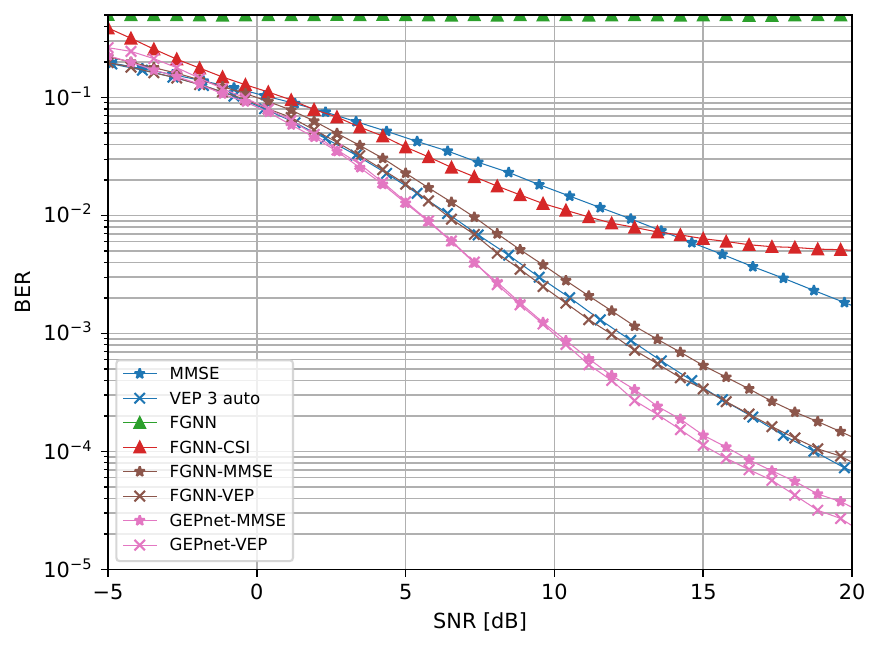}
    \caption{\gls{BER} comparison for $4\times 4$ \gls{MU-MIMO} with Rayleigh channel and perfect \gls{CSI} with QPSK modulation}
    \label{fig:ber_mimo}
\end{figure}

Figure \ref{fig:ber_mimo} gives the \gls{BER} of a \gls{MU-MIMO} communication with $4$ transmitting antennas and $4$ antennas at the base station. The channel is an ergodic Rayleigh MIMO channel with i.i.d coefficients $h_{i,j} \sim \mathcal{CN}(0,1)$.

The FGNN without any \gls{CSI} cannot detect the symbols. The red curve shows that if we use \gls{CSI} then the neural network can detect symbols but hits a floor around an error rate of $0.5 \times 10^{-2}$. The joint use with a \gls{SISO} detector breaks this floor, but we see that the neural networks based on the factor graph FGNN-MMSE and FGNN-VEP  is unable to outperform \gls{VEP}. The GEPnet approach reaches better performance, but its use with MMSE and VEP gives almost the same results. This could be expected since we use QPSK on a $4\times 4$ system. Simulations with a $16\times 16$ MIMO system with $16-QAM$ modulation showed better results for GEPnet-VEP compared to GEPnet-MMSE.

\subsubsection{Channel with \gls{ISI}} 
\begin{figure}[h]
    \includegraphics[width=.48\textwidth]{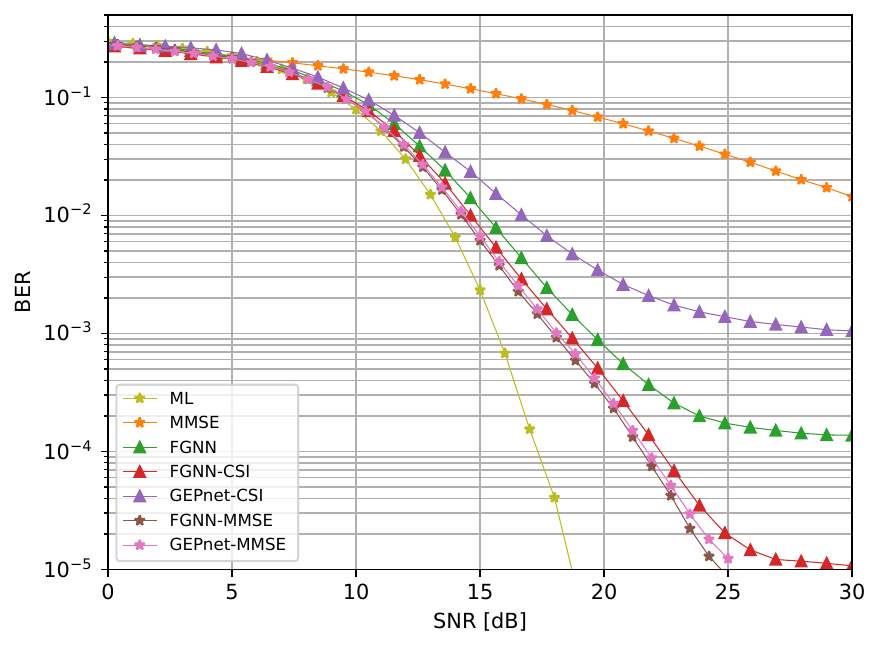}
    \caption{\gls{BER} comparison for $64$ symbole transmission over Proakis C channel and perfect \gls{CSI} with QPSK modulation}
    \label{fig:ber_isi}
\end{figure}

Figure \ref{fig:ber_isi} gives the \gls{BER} of $K=64$ symbols over the Proakis C channel with channel impulse response $[0.227, 0.460, 0.688, 0.460, 0.227]$. Neural networks combined with \gls{VEP} did not bring any improvement compared to their use with \gls{MMSE} so we removed them on this figure for visibility. The \gls{ML} bound in yellow is also added to highlight the theoretical limitation. The purple curve "GEPnet-CSI" correspond to the module in \ref{alg:GNNmoduleBis} without any prior \gls{SISO} detection and only the information from the \gls{CSI}.

On this kind of transmission, the factor graph neural network without any \gls{CSI} can detect the symbols and hits a floor around $10^{-4}$. We conjecture that this is due to the channel sparsity and the fact that its values remain constant across time steps. This is likely that a model learned for a specific channel will not generalize well to other channel models. Adding \gls{CSI} lowers this floor to $10^{-5}$. 
There is not much gain in adding information from prior \gls{SISO} detectors to \gls{FGNN} such as \gls{MMSE} except that it breaks the floor. 
The pink and purple curves show that the module which works on $\mathbf{H}^T\mathbf{H}$ needs prior detection to efficiently estimate the symbols.
We tried this same simulation with scalar \gls{AMP} instead of \gls{VEP} and this solution gave a similar performance to FGNN-MMSE without any gradient issues.

\section{Conclusion and perspectives}
\label{sec:conclusion}

We studied two approaches on how to define a \gls{GNN} for symbol detection. The first one called \gls{FGNN} is directly based on the factor graph defined by the channel matrix. We presented a unified vision of this module and explained how to modify it given the available domain knowledge such as \gls{CSI}. The other one works only on the message between users. Our results show that the \gls{FGNN} performs poorly on fully connected graphs such as the ones for \gls{MU-MIMO}, but gives promising results for \gls{ISI} channel models. It is indeed able to estimate the transmitted signal without prior estimation from a \gls{SISO} detector. 

Future work will investigate a less complex implementation of the neural network or explore how to improve the initialization of the different nodes. For example in \cite{michonGNNGRU}, we observed that the aggregation step is not always needed to obtain the optimal performance. Using graph convolution as proposed in \cite{lu2024gcepnetgraphconvolutionenhancedexpectation} to reduce the complexity could be interesting for \gls{ISI} channels.
It could be interesting to find the optimal parameters such as the activation function or amount of iterations for our different networks using a hyperparameters search library such as tune \cite{liaw2018tune} since the resulting parameters could provide information on the dynamics of different neural networks.

\bibliographystyle{IEEEtran}
\bibliography{IEEEabrv,main}

\end{document}